\documentclass[11pt,a4paper]{article}
\usepackage[margin=27mm]{geometry}
\usepackage{amsmath,amssymb,bm,graphicx,cite,microtype,xcolor}
\usepackage{comment}
\newcommand{\ket}[1]{\left|#1\right\rangle}
\numberwithin{equation}{section}
\newcommand{\quotes}[1]{``#1''}

\usepackage{hyperref}
\hypersetup{
  colorlinks=true,
  linkcolor=blue!60!black, 
  citecolor=blue!60!black, 
  pdftitle={How to construct flat bands: Molecules in harmony},
  pdfauthor={Hosho Katsura and Isao Maruyama}
}

\begin{document}

\begin{center}
{\LARGE\bfseries How to construct flat bands\par}
\smallskip
{\Large\itshape Molecules in harmony\par}
\bigskip
{\large Hosho Katsura$^{1}$ and Isao Maruyama$^{2}$\par}
\medskip
{\small $^1$Department of Physics, Graduate School of Science, The University of Tokyo\\
$^2$Faculty of Information Engineering, Fukuoka Institute of Technology\par}
\end{center}

\begin{abstract}
We present two general mechanisms for constructing tight-binding models with flat (dispersionless) bands, emphasizing the correspondence between a hopping matrix and its underlying graph. 
In the first mechanism, an extensive imbalance between the numbers of sites on the two sublattices of a bipartite graph guarantees a macroscopic number of zero modes provided on-site potentials vanish, even with arbitrary random or complex hopping. 
Squaring the hopping matrix then reveals how this mechanism also underlies the flat bands on line graphs and in the Tasaki model.
In the second mechanism, resonances between molecular orbitals lead to flat bands at various energies, which we illustrate through the correspondence between flux-threaded coupled rings and decorated square lattices.
\end{abstract}

\begin{quote}\small
\emph{Note on the English edition.} This is a revised translation of our Japanese article published in \emph{Kotai Butsuri} (Solid State Physics) \textbf{50}, No.~5, 257--270 (May 2015). 
ChatGPT and Google Gemini were used to assist with the English translation and subsequent revisions. 
We have corrected several technical points while retaining the perspective, references, and affiliations of the original article.
\end{quote}

\section{Introduction}
Systems exhibiting unusual band structures (dispersion relations) have attracted considerable attention in condensed matter physics. A prime example is provided by Dirac electron systems in graphene and on the surfaces of topological insulators, for which \emph{Kotai Butsuri} previously published a special issue \cite{kotai_Dirac}. The hallmark of Dirac electrons in solids is that, like massless relativistic particles, their energy varies linearly with momentum near a Dirac point. 
At the opposite extreme, the one-particle energy is independent of momentum throughout the Brillouin zone, yielding a dispersionless band known as a \textbf{flat band}. Such a band can be viewed as the limit in which the effective mass diverges everywhere.

Flat bands have played an important role as an ideal arena for nonperturbative studies of ground states in interacting many-body systems. In ordinary models of itinerant electrons, kinetic energy and interactions compete. 
Within a single flat band, however, all many-body states with a fixed number of electrons have the same kinetic energy, so even a weak interaction can determine the nature of the ground state.

During the 1990s, extensive efforts were devoted to \textbf{Hubbard models} with flat or nearly flat bands. This line of research was initiated by rigorous mathematical studies by Mielke and Tasaki \cite{Mielke_1991,Tasaki_1992,Mielke_Tasaki_1993}, who proved that such models possess ferromagnetic ground states at appropriate fillings.\footnote{Tasaki also constructed rigorous examples of ferromagnetism in Hubbard models with neither a singular interaction nor a singular density of states \cite{Tasaki_1995}. For introductory articles on this series of mathematical results, see Tasaki's articles in \emph{Kotai Butsuri} \cite{kotai_Tasaki} and in the \emph{Bulletin of the Physical Society of Japan} \cite{kaishi_Tasaki}.} Subsequent numerical studies and comprehensive surveys of candidate materials hosting flat bands are summarized in the textbook by Kusakabe and Aoki \cite{Kusakabe_text}.

It has also been recognized that flat bands arise in a wide variety of non-electronic systems. In frustrated antiferromagnets such as the kagome antiferromagnet, a flat magnon band emerges, and the ground state just below the saturation magnetic field can be understood as a crystal of localized magnons \cite{Schulenburg_2002,Zhitomirsky_2004}. Other proposed platforms include bosons \cite{Wu_2007,Wu_2008} and fermions \cite{Shen_2010,Apaja_2010} in optical lattices, photons in networks of metallic waveguides (\quotes{heavy light}) \cite{Endo_2010}, and polaritons in circuit quantum electrodynamics \cite{Koch_2010}.\footnote{Beyond condensed matter physics, flat bands also appear in lattice field theory, where Dagotto and collaborators explored a way around the assumptions of the Nielsen--Ninomiya theorem \cite{Dagotto_1986}.}

In 2011, the physics of flat bands entered a new phase when three groups independently devised explicit constructions of \textbf{nearly flat bands with nonzero Chern numbers} \cite{Tang_2011,Sun_2011,Neupert_2011}. The underlying idea is simple. Consider a charged particle moving in a two-dimensional continuum under a uniform perpendicular magnetic field. Its energy spectrum consists of Landau levels, each with a degeneracy proportional to the magnetic flux through the sample. In this sense, a Landau level is the continuum counterpart of a flat band. At low temperatures, two-dimensional electron systems exhibit the integer and fractional quantum Hall effects \cite{Yoshioka_text,Aoki_Nakajima_text}, raising the natural question of whether lattice systems with flat bands can support analogous phenomena.

In two-dimensional periodic tight-binding models, examples of bands with nonzero Chern numbers---and hence lattice realizations of the integer quantum Hall effect---were already known, such as the Hofstadter model \cite{Hofstadter_1976} and Haldane's honeycomb model \cite{Haldane_1988}. Motivated by these models, our group and another group independently attempted to endow a flat band with a nonzero Chern number by threading local magnetic fluxes through individual plaquettes \cite{Katsura_Maruyama_2010,Green_2010}. These attempts failed for a reason that is now well understood: in a two-dimensional periodic tight-binding model with finitely many orbitals per unit cell and strictly finite-range hopping, an isolated, exactly flat band necessarily has zero Chern number \cite{Seidel_2014}.\footnote{The Berry curvature can still vary across the Brillouin zone; only its integral over the Brillouin zone must vanish.} The key breakthrough in Refs.~\cite{Tang_2011,Sun_2011,Neupert_2011} was to relax exact flatness and allow a small nonzero bandwidth compared with the gap to other bands.

At fractional filling, interactions within such 
a nearly flat topological band can stabilize a lattice analog of a fractional quantum Hall state, known as a \textbf{fractional Chern insulator}. Lattice systems offer several advantages over continuum Landau levels: topologically nontrivial phases can occur even when the net magnetic flux per unit cell vanishes, and related constructions with pairs of bands carrying opposite Chern numbers can preserve time-reversal symmetry. Experimentally, searching for systems with large many-body gaps may make fractional quantum Hall physics accessible at higher temperatures. Proposed settings include oxide interfaces \cite{Okamoto_2011}, organometallic frameworks \cite{Liu_2013}, and ultracold atomic gases \cite{Yao_2013,Cooper_2013}. For reviews, see Refs.~\cite{Parameswaran_2013,Bergholtz_2013}.

\medskip

%
Rather than pursuing these recent many-body developments further, the present article focuses on a more basic question: \emph{which patterns of hopping in tight-binding models give rise to flat bands, and why?} Although many earlier constructions were tailored to specific many-body problems, we will show that these seemingly disparate approaches share a common underlying mathematical structure once we examine the graph associated with the hopping matrix.

For this purpose, it is convenient to set aside the notion of a \quotes{band} for a moment. In what follows, we speak of a flat band whenever a one-particle energy eigenvalue exhibits a degeneracy proportional to the system size. This broader perspective allows us to treat systems without translational symmetry, where crystal momentum cannot be defined. Indeed, early examples of flat bands were found in amorphous solids \cite{Weaire_Thorpe_1971,Straley_1972} and quasicrystals \cite{Kohmoto_Sutherland_1986}. Moreover, the same reasoning applies to orbital degeneracies in finite molecules, which will serve as useful building blocks for constructing flat bands on periodic lattices.

\section{Tight-binding models and the hopping matrix}
All constructions in this article rely only on one-particle quantum mechanics. Nevertheless, we begin with the second-quantized formulation of tight-binding models, both because it provides a transparent connection to many-particle eigenstates of noninteracting systems and because it is standard in the literature on interacting flat-band models. We also introduce the basic graph-theoretic terminology used in subsequent sections.

\subsection{Definition of the model}
Consider a generic tight-binding model on a finite lattice $\Lambda$ with sites labeled $i=1,2,\dots,N$. Let $c_i^\dagger$ and $c_i$ be the creation and annihilation operators for a particle localized at site $i$, respectively. These operators satisfy the fermionic or bosonic (anti)commutation relations
\begin{equation}
[c_i, c_j]_{\pm} = [c^\dagger_i, c^\dagger_j ]_{\pm} =0,\qquad
[ c_i, c^\dagger_j ]_{\pm} = \delta_{i,j},
\end{equation}
where $[A, B]_{\pm} = AB \pm BA$, with the $+$ ($-$) sign corresponding to fermions (bosons). For simplicity, we suppress spin and other internal degrees of freedom.\footnote{Internal degrees of freedom can be incorporated without changing the discussion by combining the site index and internal index into a single composite site label.} The Hamiltonian is given by
\begin{equation}
H = \sum^N_{i,j=1} t_{i,j} c^\dagger_i c_j.
\end{equation}
We refer to the $N\times N$ Hermitian matrix ${\sf T}=(t_{i,j})$ (satisfying $t_{j,i}=t_{i,j}^*$) as the \textbf{hopping matrix}. Its diagonal entries represent on-site potentials, and we take the off-diagonal entries themselves as the hopping amplitudes, with no extra minus sign.

\subsection{Construction of eigenstates}
Both the one-particle and many-particle eigenstates of $H$ are obtained by diagonalizing ${\sf T}$. Choose an orthonormal eigenbasis $\{{\bm\varphi}^{(k)}\}_{k=1}^N$ of ${\sf T}$ with eigenvalues $\varepsilon_k$ ($k=1,2,\dots,N$). At each site $i$, the Schr\"odinger equation reads
\begin{equation}
\sum_{j=1}^N t_{i,j}\varphi^{(k)}_j = \varepsilon_k \varphi^{(k)}_i.
\label{eq:Sch1}
\end{equation}
Using ${\bm\varphi}^{(k)}$, we define the creation operator
\begin{equation}
a^\dagger_k = \sum_{i=1}^N \varphi^{(k)}_i c^\dagger_i.
\end{equation}
Applying the identity $[AB, C]_{-} = A[B,C]_{\pm} \mp [A,C]_{\pm} B$, we obtain the commutation relation
\begin{equation}
[ H, a^\dagger_k ]_- = \varepsilon_k a^\dagger_k.
\label{eq:eigen_op1}
\end{equation}
Consequently, if $\ket{0}$ denotes the vacuum state containing no particles, then
\begin{equation}
H a^\dagger_k \ket{0} = [ H, a^\dagger_k ]_- \ket{0} = \varepsilon_k a^\dagger_k \ket{0},
\label{eq:eigen1}
\end{equation}
where we used $c_i\ket{0}=0$ for all $i$. Thus $a_k^\dagger$ creates a one-particle eigenstate of energy $\varepsilon_k$.

Because Eq.~\eqref{eq:eigen_op1} has the same form as the ladder-operator relation for a harmonic oscillator, the many-particle eigenstates of $H$ can be constructed directly as
\begin{equation}
\ket{n_1, n_2, \dots, n_N} = (a^\dagger_1)^{n_1} (a^\dagger_2)^{n_2} \cdots (a^\dagger_N)^{n_N} \ket{0},
\label{eq:eigen_st1}
\end{equation}
up to normalization. For bosons, each occupation number $n_k$ can be any nonnegative integer; for fermions, $(a_k^\dagger)^2=0$, so $n_k\in\{0,1\}$ by the Pauli exclusion principle. Commuting $H$ successively through the product from the left yields
\begin{equation}
H \ket{n_1, n_2, \dots, n_N} = \left( \sum_{k=1}^N n_k \varepsilon_k \right) \ket{n_1, n_2, \dots, n_N}.
\end{equation}
The total energy is the sum of the occupied one-particle energies weighted by their occupation numbers $n_k$, and the total particle number is $\sum_{k=1}^N n_k$.

\subsection{Graphs and the hopping matrix}
Suppose an eigenvalue of ${\sf T}$ has multiplicity $M$. Our criterion for a flat band is that $M/N$ approach a positive constant as the lattice $\Lambda$ is systematically enlarged. While this is trivially achieved in the atomic limit (where all sites are disconnected), our interest lies in flat bands produced by nontrivial destructive interference among hopping amplitudes. To describe the network of hopping connections systematically, we use the language of graph theory.

A graph $G = (V, E)$ consists of a set $V$ of vertices (sites) and a set $E$ of edges (bonds); in physics terminology, this is simply a finite lattice. We denote by $(i, j)$ the edge connecting two vertices $i, j \in V$. If $e = (i, j) \in E$, we say that $e$ is \textbf{incident} on $i$ and $j$, and that $i$ and $j$ are \textbf{adjacent}. A sequence in which vertices and edges alternate,
\begin{equation}
p = (i_1, e_1, i_2, e_2, \dots, i_k, e_k, i_{k+1}),
\end{equation}
with $e_\ell=(i_\ell,i_{\ell+1})$ for each $\ell=1,2,\dots,k$, is called a \textbf{walk} of length $k$; a walk with no repeated vertices is called a \textbf{path}. If the vertex set $V$ can be partitioned into two disjoint subsets $A$ and $B$ such that no edge connects two vertices within $A$ or within $B$, then $G$ is called \textbf{bipartite}. In solid-state physics, $A$ and $B$ are referred to as the $A$ and $B$ sublattices, respectively. Figure~1(a) shows an example of a bipartite graph: coloring the vertices in $A$ black and those in $B$ white makes it clear that no edge connects two vertices of the same color.

\begin{figure}[htbp]
  \centering
  \includegraphics[width=0.5\linewidth]{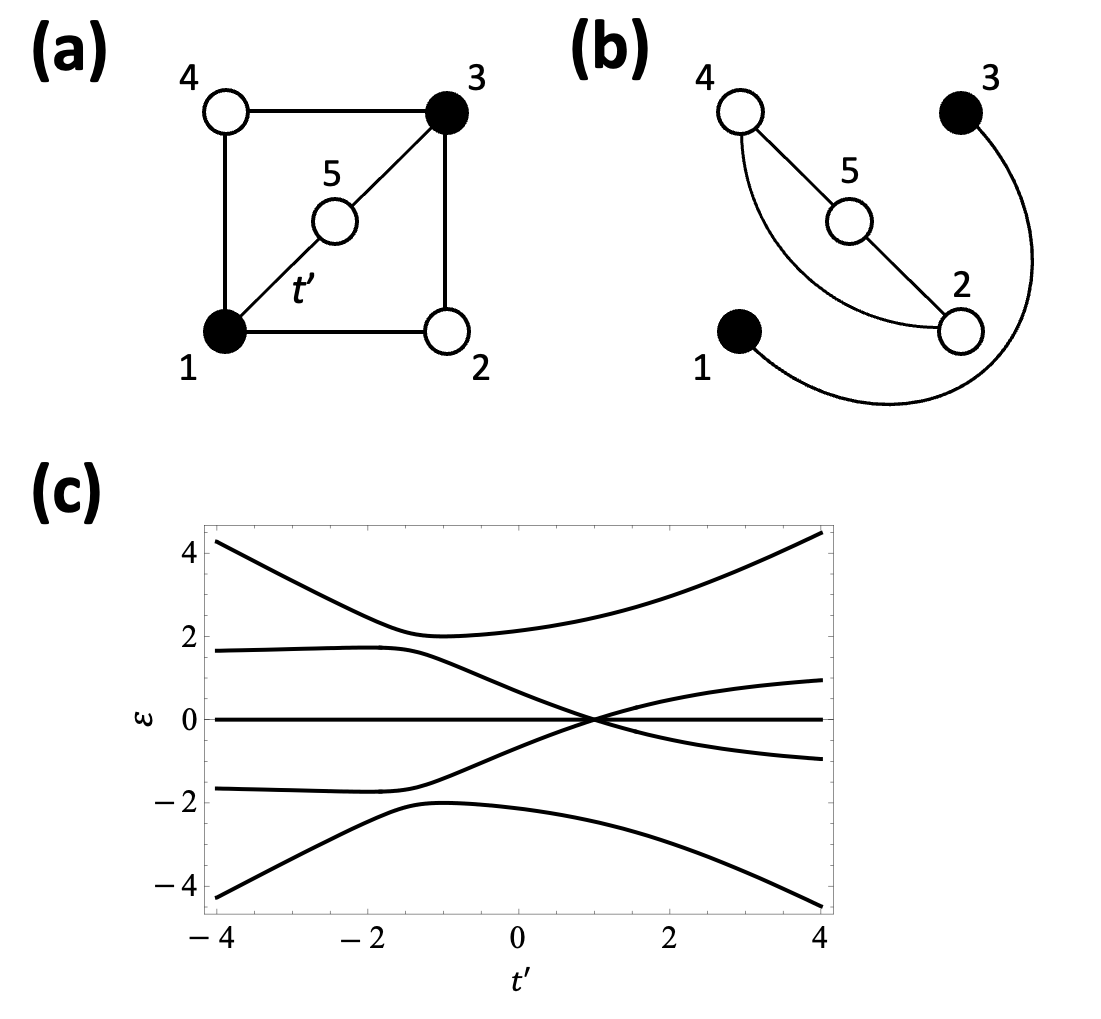}
  \caption{(a) Example of a bipartite graph corresponding to the matrix ${\sf T}$ in Eq.~\eqref{eq:ex1}.
The hopping amplitude between sites 1 and 5 is $t'$, and it is $t$ on all other bonds.
(b) Graph corresponding to ${\sf T}^2$.
(c) Eigenvalues of ${\sf T}$ plotted as a function of $t'$ (with $t=1$).}
  \label{fig:picture1}
\end{figure}

To associate a graph with an $N\times N$ Hermitian matrix ${\sf M}=(m_{i,j})$, we place a vertex at each site and draw an edge between distinct sites $i$ and $j$ whenever $m_{i,j}\ne 0$, ignoring diagonal entries (no self-loops are drawn). For example, consider the matrix
\begin{equation}
{\sf T} =
\begin{pmatrix}
0 & t & 0 & t & t' \\
t & 0 & t & 0 & 0 \\
0 & t & 0 & t & t \\
t & 0 & t & 0 & 0 \\
t' & 0 & t & 0 & 0
\end{pmatrix} ,
\label{eq:ex1}
\end{equation}
with real $t$ and $t'$. For nonzero $t$ and $t'$, the corresponding graph is shown in Fig.~1(a).

A particularly useful feature of this correspondence is that it naturally extends to powers of the hopping matrix. Each off-diagonal entry $({\sf T}^2)_{i,j}=\sum_\ell t_{i,\ell}t_{\ell,j}$ sums over all two-step walks from $j$ to $i$. 
In the example above, sites 2 and 5 are connected by two-step walks via site 1 and via site 3; Fig.~1(b) shows the resulting graph of ${\sf T}^2$ (assuming no accidental cancellations between paths). 
On a bipartite graph with zero on-site potentials ($t_{i,i}=0$), every two-step walk returns to the starting sublattice, so the graph of ${\sf T}^2$ splits completely into two disconnected subgraphs on $A$ and $B$. Since squaring a matrix simply squares its eigenvalues, this observation allows us to relate the spectra of tight-binding models defined on three different lattices.

\section{Imbalance-type flat bands}
In this section, we discuss flat bands that arise robustly, independent of the specific values of the hopping amplitudes. On a bipartite lattice, such flat bands originate from a macroscopic difference between the numbers of sites on the two sublattices; we therefore refer to this mechanism as the \emph{imbalance} mechanism. A similar argument appears in Sutherland's work on quasicrystals \cite{Sutherland_1986}.

\subsection{Bipartite graphs}
Consider a hopping matrix ${\sf T}$ whose graph $G$ is bipartite and whose diagonal entries vanish ($t_{i,i}=0$ for all $i=1,2,\dots,N$). In this case, the spectrum of ${\sf T}$ is symmetric about zero: if $\varepsilon$ is an eigenvalue, then so is $-\varepsilon$.

To see this, label the vertices of $G$ so that $i=1,2,\dots,|A|$ belong to $A$ and $i=|A|+1,\dots,N$ belong to $B$.\footnote{Throughout this article, $|S|$ denotes the number of elements in a set $S$.} Then ${\sf T}$ takes the block off-diagonal form
\begin{equation}
{\sf T} = \begin{pmatrix}
				{\sf O} & {\sf T}_{AB} \\
   				{\sf T}_{BA} & {\sf O}
            \end{pmatrix},
\qquad
{\sf T}_{BA} = {\sf T}_{AB}^\dagger ,
\label{eq:Tmat1}
\end{equation}
where ${\sf O}$ denotes the zero matrix. If ${\bm \varphi} = \begin{pmatrix} {\bm \varphi}_A \\ {\bm \varphi}_B \end{pmatrix}$ is an eigenvector of ${\sf T}$ with eigenvalue $\varepsilon$, then ${\bm \varphi}' = \begin{pmatrix} {\bm \varphi}_A \\ -{\bm \varphi}_B \end{pmatrix}$ is an eigenvector with eigenvalue $-\varepsilon$. Equivalently, ${\sf T}$ anticommutes with the diagonal matrix
\begin{equation}
{\sf C} = \mathrm{diag}\bigl(\overbrace{1,\dots,1}^{|A|\ \text{entries}},\ \overbrace{-1,\dots,-1}^{|B|\ \text{entries}}\bigr),
\end{equation}
that is, ${\sf C}{\sf T}{\sf C} = -{\sf T}$, a property often referred to as chiral symmetry.

While nonzero eigenvalues necessarily come in $\pm\varepsilon$ pairs, $\varepsilon=0$ is an exception because ${\bm\varphi}$ and ${\sf C}{\bm\varphi}$ can be proportional. Consequently, when the total number of sites $N$ is odd, there must be at least one zero mode, as illustrated in Fig.~1(c).

We can obtain a much stronger lower bound by counting the sites on each sublattice separately. Without loss of generality, assume $|B|\ge |A|$ and consider the square of the hopping matrix,
\begin{equation}
{\sf T}^2 =
\begin{pmatrix}
{\sf T}_{AB}{\sf T}_{BA} & {\sf O} \\
{\sf O} & {\sf T}_{BA}{\sf T}_{AB}
\end{pmatrix} .
\label{eq:Tmat2}
\end{equation}
As seen in Fig.~1(b), the corresponding graph splits into two pieces living solely on the $A$ and $B$ sublattices. Defining the block matrices ${\sf S}_A={\sf T}_{AB}{\sf T}_{BA}$ and ${\sf S}_B={\sf T}_{BA}{\sf T}_{AB}$, we have the following three properties:
\begin{enumerate}
\item All eigenvalues of ${\sf S}_A$ and ${\sf S}_B$ are nonnegative ($\ge 0$).
\item The nonzero eigenvalues of ${\sf S}_A$ and ${\sf S}_B$ coincide, including multiplicities.
\item ${\sf S}_B$ has at least $|B|-|A|$ zero eigenvalues.
\end{enumerate}
Because ${\sf T}$ and ${\sf T}^2$ have the same number of zero eigenvalues, property 3 implies that ${\sf T}$ has at least $|B|-|A|$ zero eigenvalues. 
In the example of Fig.~1(a), this bound gives $3-2=1$, guaranteeing at least one zero mode for any values of $t$ and $t'$ (Fig.~1(c)).

%
The proof of properties 1--3 is elementary. Write ${\sf D}={\sf T}_{AB}$, so that ${\sf S}_A={\sf D}{\sf D}^\dagger$ and ${\sf S}_B={\sf D}^\dagger{\sf D}$. For any vector ${\bm\psi}\in\mathbb{C}^{|B|}$,
\[
 \langle{\bm\psi},{\sf S}_B{\bm\psi}\rangle
 =\langle{\bm\psi},{\sf D}^\dagger {\sf D}{\bm\psi}\rangle=\|{\sf D}{\bm\psi}\|^2\ge 0,
\]
and the same argument with ${\sf D}^\dagger$ in place of ${\sf D}$ applies to ${\sf S}_A$, proving property 1. Next, suppose ${\sf S}_B{\bm\psi}=\lambda{\bm\psi}$ with $\lambda>0$ and ${\bm\psi}\ne{\bm 0}$. Then ${\sf D}{\bm\psi}\ne{\bm 0}$ (since ${\sf D}^\dagger{\sf D}{\bm\psi}=\lambda{\bm\psi}\ne{\bm 0}$), and
\[
 {\sf S}_A({\sf D}{\bm\psi})={\sf D}({\sf S}_B{\bm\psi})=\lambda {\sf D}{\bm\psi}.
\]
Between the eigenspaces with eigenvalue $\lambda>0$, the map ${\bm\psi}\mapsto{\sf D}{\bm\psi}$ has inverse ${\sf D}^\dagger/\lambda$, so the multiplicities coincide; this proves property 2. Finally, ${\sf S}_B{\bm\psi}={\bm 0}$ implies $\|{\sf D}{\bm\psi}\|^2=\langle{\bm\psi},{\sf S}_B{\bm\psi}\rangle=0$ and hence ${\sf D}{\bm\psi}={\bm 0}$, while the converse is immediate from ${\sf S}_B={\sf D}^\dagger{\sf D}$; thus $\ker{\sf S}_B=\ker{\sf D}$. 
Since ${\sf D}$ is an $|A|\times|B|$ matrix, its rank
cannot exceed $|A|$. The rank--nullity theorem therefore gives
\[
 \dim\ker{\sf D}
 = |B|-\operatorname{rank}{\sf D}
 \ge |B|-|A|.
\]
This proves property 3.
The condition ${\sf D}{\bm\psi}={\bm 0}$ also admits a simple physical interpretation. For a zero-energy state supported entirely on the $B$ sublattice, the hopping contributions from neighboring $B$ sites must cancel at every $A$ site. Whenever $|B|>|A|$, there are more adjustable amplitudes than constraints, and hence nontrivial solutions are guaranteed to exist.

Each solution in $\ker{\sf D}$ yields a zero mode $({\bm 0},{\bm\psi})^{\rm T}$ supported exclusively on the $B$ sublattice.\footnote{Additional zero modes can appear on both sublattices if ${\sf D}$ does not have full rank.} Therefore, even if we replace ${\sf T}$ by
\begin{equation}
{\sf T}' =
\begin{pmatrix}
{\sf T}_{AA} & {\sf T}_{AB} \\
{\sf T}_{BA} & {\sf O}
\end{pmatrix},
\end{equation}
where ${\sf T}_{AA}$ is an arbitrary $|A|\times|A|$ Hermitian matrix, ${\sf T}'$ still possesses at least $|B|-|A|$ zero eigenvalues.

\medskip

Let us now turn to concrete bipartite lattices where $|B|-|A|$ grows proportionally to the system size. The best-known example is the Lieb lattice in Fig.~2(a) \cite{Lieb_1989}, whose unit cell contains one $A$ site and two $B$ sites; for $N_{\rm c}$ unit cells under periodic boundary conditions, at least $N_{\rm c}$ of the $3N_{\rm c}$ eigenvalues are zero. Similarly, the decorated honeycomb lattice in Fig.~3(a) \cite{Shima_Aoki_1993} and the Lieb lattice with dangling bonds in Fig.~4(a) each have two $A$ sites and three $B$ sites per unit cell, again giving an excess of one site per unit cell.

Crucially, translational symmetry was never used in the derivation. The lower bound $|B|-|A|$ survives completely random hopping amplitudes \cite{Inui_1994} as well as arbitrary complex hopping amplitudes \cite{Aoki_Ando_1996}. Physically, threading magnetic fluxes through closed loops of the lattice may alter the number of accidental zero modes, but it cannot remove the zero modes guaranteed by the sublattice imbalance.

\begin{figure}[htbp]
  \centering
  \includegraphics[width=0.85\linewidth]{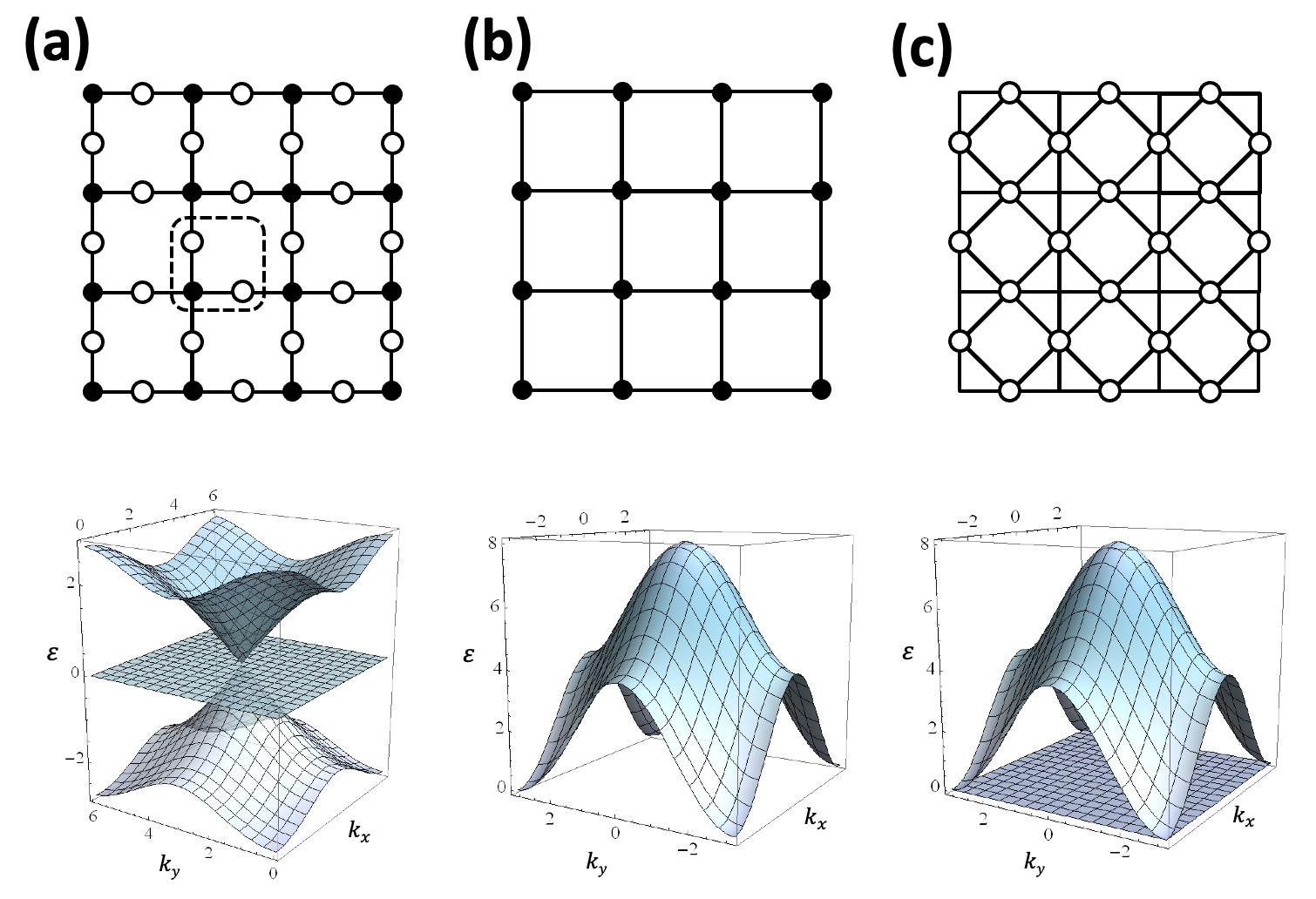}
  \caption{(a) Lieb lattice. The dashed box indicates a unit cell.
(b) Square lattice, corresponding to the matrix ${\sf S}_A$.
(c) Checkerboard lattice (the line graph of the square lattice), corresponding to the matrix ${\sf S}_B$.
The band structure for uniform hopping under periodic boundary conditions is shown below each lattice.
In (a), the hopping amplitude on each bond is set to $t=1$.}
  \label{fig:picture2}
\end{figure}

\begin{figure}[htbp]
  \centering
  \includegraphics[width=0.85\linewidth]{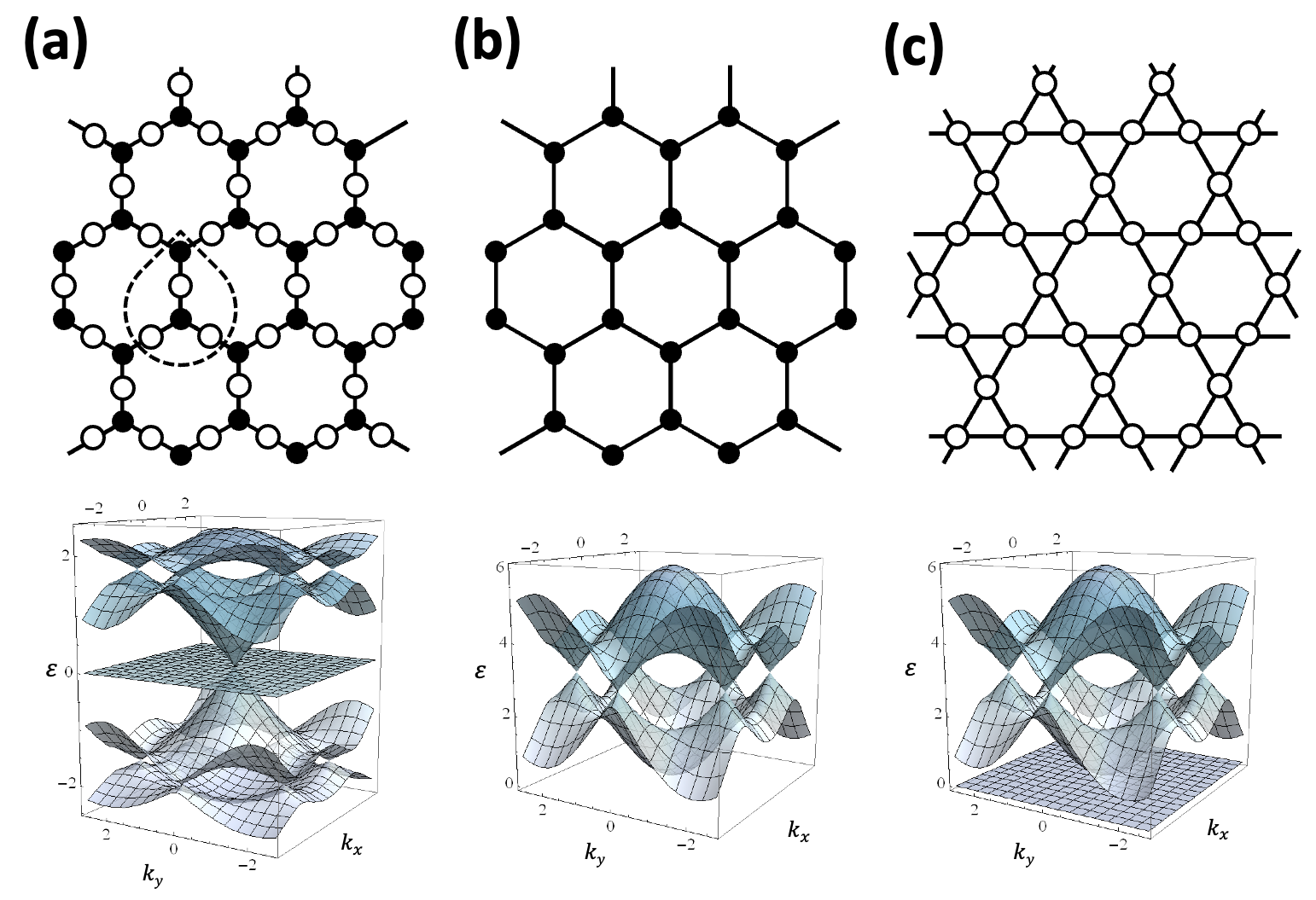}
  \caption{(a) Decorated honeycomb lattice. The dashed curve indicates a unit cell.
(b) Honeycomb lattice, corresponding to the matrix ${\sf S}_A$.
(c) Kagome lattice (the line graph of the honeycomb lattice), corresponding to the matrix ${\sf S}_B$.
The band structure for uniform hopping under periodic boundary conditions is shown below each lattice.
In (a), the hopping amplitude on each bond is set to $t=1$.}
  \label{fig:picture3}
\end{figure}

\begin{figure}[htbp]
  \centering
  \includegraphics[width=0.85\linewidth]{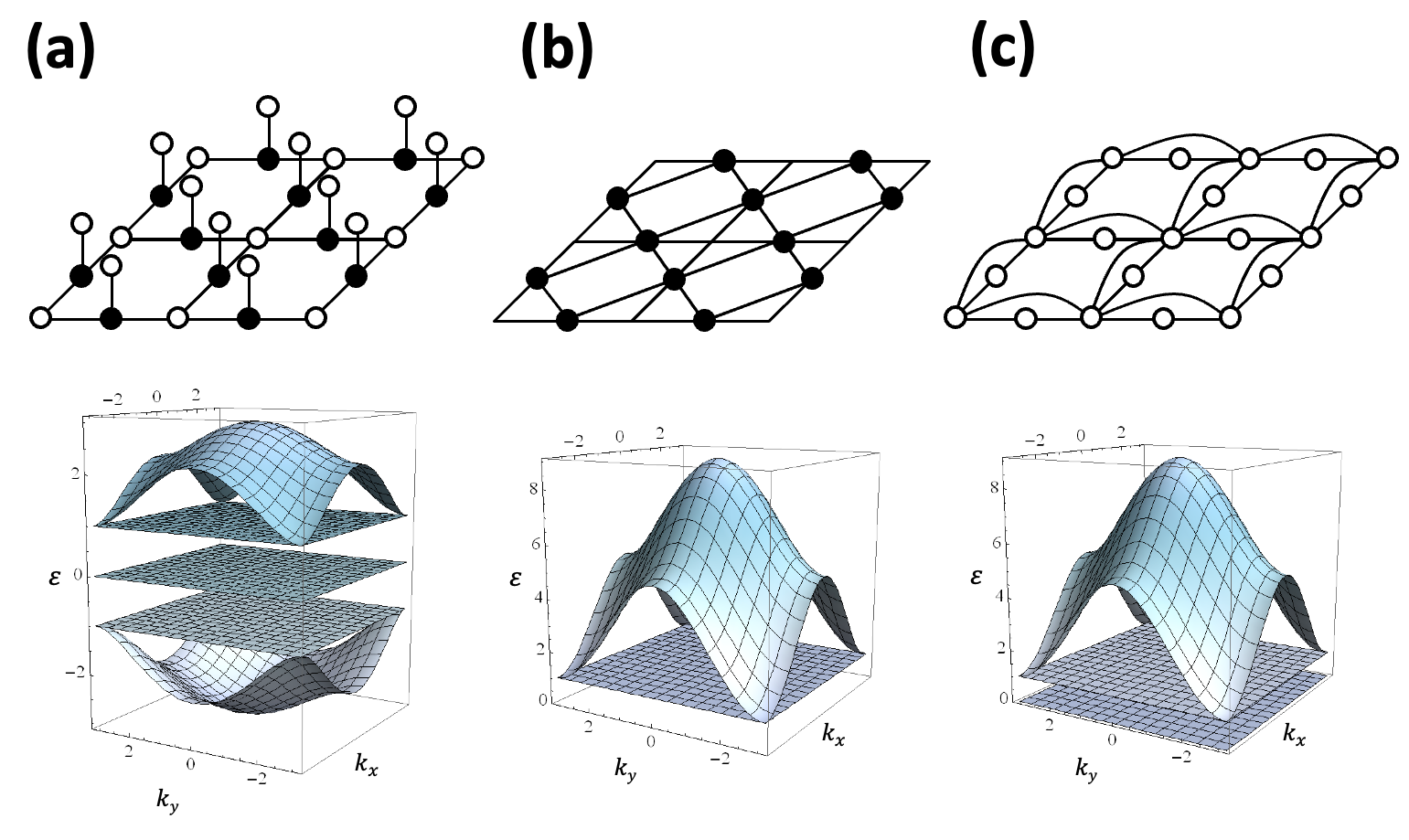}
  \caption{(a) Lieb lattice with dangling bonds.
(b) Checkerboard lattice, corresponding to the matrix ${\sf S}_A$.
(c) Network of hopping amplitudes for the Tasaki model, corresponding to the matrix ${\sf S}_B$.
The band structure for uniform hopping under periodic boundary conditions is shown below each lattice.
In (a), the hopping amplitude on each bond is set to $t=1$.}
  \label{fig:picture4}
\end{figure}

\subsection{Non-bipartite graphs}
Combining the above results with the matrix--graph correspondence yields flat-band constructions on non-bipartite graphs, most notably Mielke's \textbf{line graph} construction \cite{Mielke_line}. Starting from any simple graph $G=(V,E)$, we form a new graph $\widetilde{G}$ by inserting one vertex in the middle of every edge of $G$, replacing each edge by two bonds joining the new vertex to its endpoints.\footnote{This step resembles the decoration--iteration transformation in the Ising model \cite{Syozi_DG}.} The original vertices $V$ form sublattice $A$ of $\widetilde{G}$, and the inserted vertices form sublattice $B$, so $\widetilde{G}$ is always bipartite. For example, if $G$ is the square lattice, $\widetilde{G}$ is the Lieb lattice (Fig.~2(a)); if $G$ is the honeycomb lattice, $\widetilde{G}$ is the decorated honeycomb lattice (Fig.~3(a)).

Assign a nonzero hopping amplitude to each bond of $\widetilde{G}$ and set all on-site potentials to zero. Two vertices of $B$ are two steps apart in $\widetilde{G}$ precisely when the corresponding edges of $G$ share a vertex, which is the definition of adjacency in the line graph $L(G)$. Thus ${\sf S}_B$ defines a tight-binding model on $L(G)$, while ${\sf S}_A$ defines one on $G$ itself, with the diagonal entries generated by squaring retained as on-site potentials in both models.

For uniform hopping with $t=1$, ${\sf S}_B$ is the adjacency matrix of $L(G)$ plus twice the identity, whereas ${\sf S}_A$ is the adjacency matrix of $G$ plus the diagonal matrix of vertex degrees. By property 2 discussed in the previous subsection, their nonzero spectra coincide, and whenever $|E|>|V|$, the line graph has $|E|-|V|$ more zero modes than the original graph. In particular, the band structures of the uniform-hopping honeycomb lattice (graphene) and the kagome lattice agree---up to an overall energy shift and rescaling---apart from the flat band (Figs.~3(b) and 3(c)). The same correspondence holds between the square and checkerboard lattices (Figs.~2(b) and 2(c)). These relations do not appear to be as widely appreciated as they deserve.

The method of squaring the hopping matrix is not restricted to line graphs. For example, consider the bipartite graph in Fig.~4(a) with uniform hopping $t_{i,j}=t$ on adjacent sites. Then ${\sf S}_A$ is the hopping matrix of the checkerboard lattice, while ${\sf S}_B$ is that of the Tasaki model \cite{Tasaki_1992}. From the line-graph construction, the checkerboard lattice hosts a flat band; here, the dangling bonds shift this flat band to $\varepsilon=t^2$. Combining this with properties 2 and 3 of ${\sf S}_A$ and ${\sf S}_B$ discussed earlier, we conclude that the Tasaki model exhibits two flat bands, at $\varepsilon=0$ and $\varepsilon=t^2$ (Fig.~4(c)).

\medskip

Thus, a single algebraic operation on a bipartite graph reveals that the Lieb, Mielke, and Tasaki constructions---often studied separately---are in fact close \quotes{relatives}. Although we have focused on two-dimensional examples for simplicity, three-dimensional generalizations follow 
in the same way \cite{Franz_2010}.

\section{Resonance-type flat bands}
In this section, we turn to a second mechanism in which the existence of flat bands depends sensitively on the values of the hopping amplitudes. Because these flat bands arise when energy levels of small clusters, or \quotes{molecules}, embedded in the lattice coincide, we call them \emph{resonance-type} flat bands---the origin of our subtitle. Unlike imbalance-type flat bands, resonance-type flat bands are 
sensitive to variations in $t_{i,j}$, but they can appear at multiple nonzero energies.

\begin{figure}[htbp]
  \centering
  \includegraphics[width=0.68\linewidth]{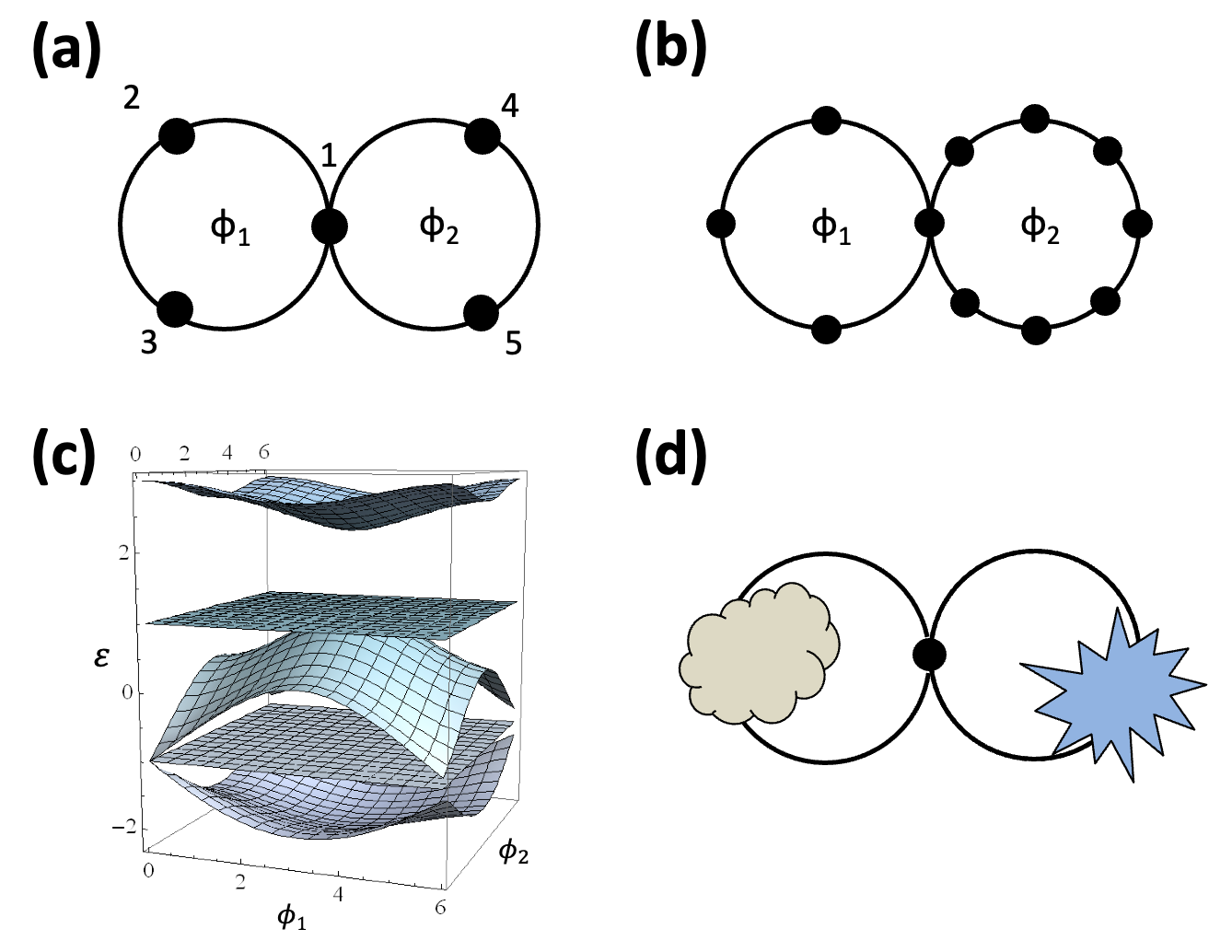}
  \caption{Coupled rings threaded by magnetic flux. Panel (a) hosts two idle states and (b) three idle states (eigenstates whose energies do not change when the fluxes are varied).
(c) Eigenvalues of ${\sf T}$ plotted over $0 \le \phi_1,\phi_2 \le 2\pi$ (with $t=1$).
(d) Generalized flux-ring problem: when the eigenenergies of the two \quotes{molecules} on the left and right rings coincide, an idle state appears.}
  \label{fig:picture5}
\end{figure}

\subsection{Coupled flux-threaded rings}
Consider first a finite system that at first glance seems unrelated to flat bands: two three-site rings joined at a single common site (site 1), as shown in Fig.~5(a). Let $\phi_1$ and $\phi_2$ denote the Aharonov--Bohm phases acquired in going around the left and right rings. 
For real $t\ne 0$, we may choose a gauge in which the hopping matrix is
\begin{equation}
{\sf T}=\begin{pmatrix}
0 & t e^{i\phi_1} & t & t & t e^{i\phi_2} \\
t e^{-i\phi_1} & 0 & t & 0 & 0 \\
t & t & 0 & 0 & 0 \\
t & 0 & 0 & 0 & t \\
t e^{-i\phi_2} & 0 & 0 & t & 0
\end{pmatrix} .
\label{eq:ring1}
\end{equation}
As shown in Fig.~5(c), regardless of how we vary $\phi_1$ and $\phi_2$, two eigenvalues remain pinned at $\varepsilon=\pm t$. Following the terminology introduced for continuum rings \cite{Avishai_2009}, we call the corresponding eigenstates \quotes{idle states} (note that their wave functions can still depend on the fluxes). More generally, for two coupled rings of $p$ and $q$ sites (counting the junction site in each ring), there are $\gcd(p,q)-1$ such flux-independent levels; Fig.~5(b) illustrates the case $p=4$, $q=8$.

To understand why idle states arise, consider the vector ${\bm\varphi}_1=(0,1,1,0,0)^{\rm T}$ supported on sites 2 and 3 of the left ring in Fig.~5(a). For $\varepsilon_k=t$, ${\bm\varphi}_1$ satisfies the Schr\"odinger equation~\eqref{eq:Sch1} at every site except the junction $i=1$. Likewise, ${\bm\varphi}_2=(0,0,0,1,1)^{\rm T}$ supported on sites 4 and 5 of the right ring satisfies Eq.~\eqref{eq:Sch1} for all $i\ne 1$ with $\varepsilon_k=t$. At the junction $i=1$, these two vectors contribute $t(1+e^{i\phi_1})$ and $t(1+e^{i\phi_2})$, respectively. We can cancel these contributions by forming the linear combination
\begin{equation}
{\bm \varphi} = (1+e^{i\phi_2}){\bm \varphi}_1 - (1+e^{i\phi_1}){\bm \varphi}_2,
\label{eq:idle1}
\end{equation}
which solves Eq.~\eqref{eq:Sch1} at every site.\footnote{If both $\phi_1$ and $\phi_2$ equal $\pi$ modulo $2\pi$, this combination vanishes, but in that case ${\bm\varphi}_1$ and ${\bm\varphi}_2$ are independently exact eigenvectors.} The idle state at $\varepsilon_k=-t$ is constructed in the same way from ${\bm\varphi}_3=(0,1,-1,0,0)^{\rm T}$ and ${\bm\varphi}_4=(0,0,0,1,-1)^{\rm T}$.

This argument extends directly to the general case of $p$-site and $q$-site rings. Removing the junction site leaves two open chains of $p-1$ and $q-1$ sites. Since an open chain of $n$ sites with uniform hopping $t$ has eigenvalues
\begin{equation}
\varepsilon^{(n)}_m = 2t \cos\left(\frac{m\pi}{n+1}\right),\qquad m=1,2,\dots,n,
\label{eq:chain}
\end{equation}
a shared eigenvalue requires $m/p=m'/q$. 
Writing $d=\gcd(p,q)$, the common fractions are $\ell/d$ for $\ell=1,\dots,d-1$. Each gives one eigenstate on each open chain, which can be combined to satisfy the single constraint at the junction and form an eigenstate of the coupled rings.
One can also show that no other eigenvalues remain independent of both fluxes, so the number of idle levels is precisely $\gcd(p,q)-1$. 

More generally, the same construction applies to any two \quotes{molecules} attached to a common site whenever they share an energy level (Fig.~5(d)), regardless of their shapes: the two degenerate orbitals can always be combined so that their contributions cancel at the junction.

\subsection{Flat bands on a decorated square lattice}
With a slight change of perspective, the coupled flux-ring problem provides a direct recipe for constructing flat bands. Consider the lattice in Fig.~6(a), obtained by placing two sites on each edge of the square lattice (five sites per unit cell), with uniform hopping $t_{i,j}=t$ between adjacent sites. Taking the original square lattice spacing as unity and imposing periodic boundary conditions, we introduce the Fourier-transformed operators
\[
 c_a^\dagger({\bm k})=N_{\rm c}^{-1/2}\sum_{\bm R}
 e^{-i{\bm k}\cdot{\bm R}}c_a^\dagger({\bm R}),
\]
where $c_a^\dagger({\bm R})$ creates a particle on site $a$ in unit cell ${\bm R}$. 
The bonds crossing the unit-cell boundary supply the Bloch phases $e^{ik_{\rm x}}$ and $e^{ik_{\rm y}}$, so the Bloch matrix is identical to Eq.~\eqref{eq:ring1} with $(\phi_1,\phi_2)=(k_{\rm x},k_{\rm y})$. Under the correspondence \quotes{flux $\leftrightarrow$ wave number}, a level independent of both fluxes becomes a band independent of both momentum components. The lattice therefore hosts two flat bands at $\varepsilon=\pm t$.

\begin{figure}[htbp]
  \centering
  \includegraphics[width=0.85\linewidth]{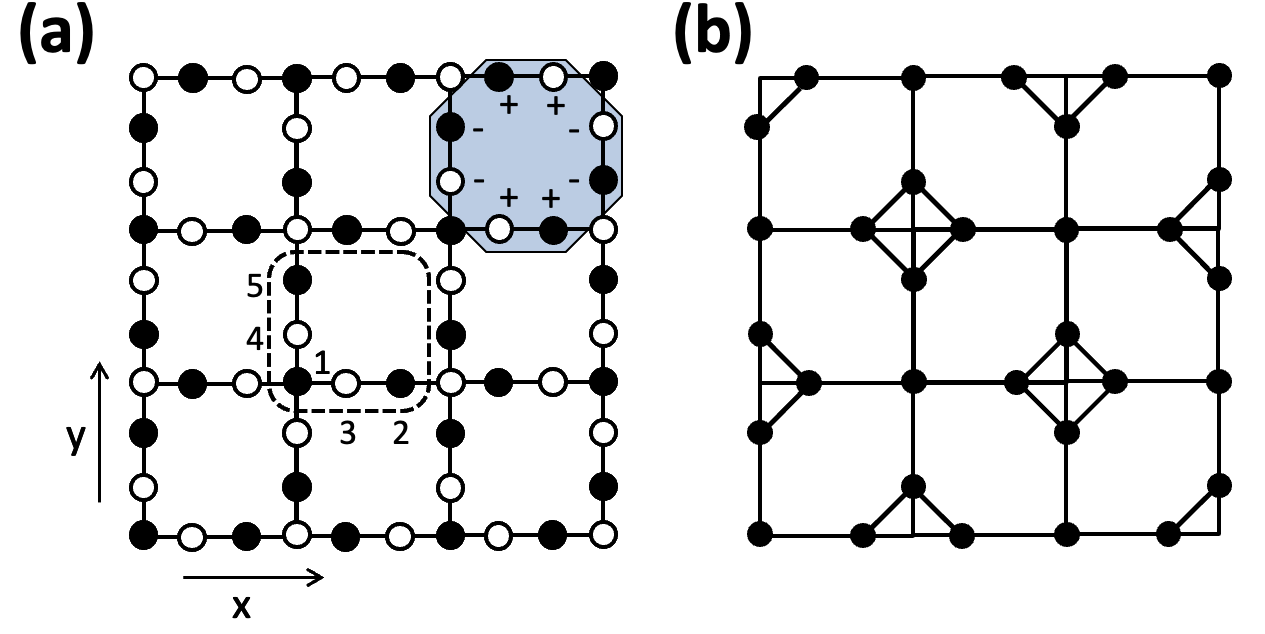}
  \caption{(a) Lattice obtained by placing two sites on each edge of the square lattice.
The dashed box indicates a unit cell.
The site labels in the unit cell correspond to those in Fig.~5(a).
The shaded region and signs depict the localized state in Eq.~\eqref{eq:localized}.
(b) Partial line graph of the square lattice, corresponding to ${\sf T}^2$ for the lattice in (a).}
  \label{fig:picture6}
\end{figure}

More generally, inserting $n$ sites on each edge of the square lattice yields two open chains of length $n$, so every energy in Eq.~\eqref{eq:chain} produces a flat band. Figure~7 shows the first three cases: for $n=1$ we recover the Lieb lattice (whose zero-energy flat band can thus be understood from both sublattice imbalance and the present mechanism), and for $n=3$ flat bands appear at $\varepsilon=0$ and $\pm\sqrt{2}t$.

Although we have used the square lattice for illustration, an analogous series of decorated honeycomb lattices can be constructed in the same way.\footnote{For a general discussion of band structures in honeycomb superlattices, see Ref.~\cite{Shima_Aoki_1993} and Chapter~3 of the textbook \cite{Kusakabe_text}.} One notable example is $\alpha$-graphyne, which has been studied extensively using first-principles calculations \cite{al_graphyne1,al_graphyne2}. Extensions to three dimensions are also straightforward: the corresponding flux-ring problem consists of three rings joined at a single node, and setting all amplitudes on one ring to zero reduces it directly to the two-ring case.

\begin{figure}[htbp]
  \centering
  \includegraphics[width=0.85\linewidth]{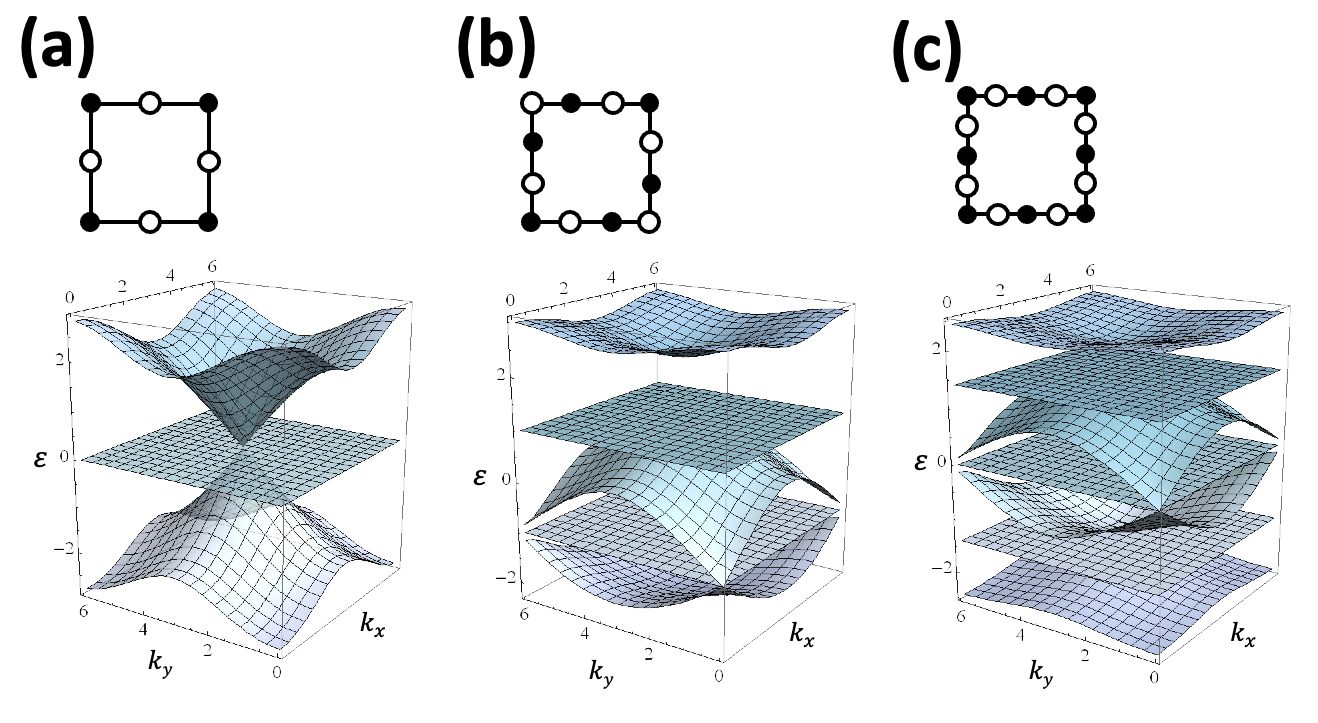}
  \caption{Lattices obtained by placing (a) one, (b) two, and (c) three sites on each edge of the square lattice.
The band structure for uniform hopping under periodic boundary conditions is shown below each lattice.
The flat-band energies correspond to the eigenenergies of the linear molecule in Eq.~\eqref{eq:chain}.}
  \label{fig:picture7}
\end{figure}

\medskip

As in the imbalance case, we can square ${\sf T}$ to generate new flat-band models. Since the lattice in Fig.~6(a) is bipartite, two steps return a particle to the same sublattice: the black sites form the lattice in Fig.~6(b), while the white sites form a translated copy, and both $\varepsilon=\pm t$ levels map to $\varepsilon=t^2$. This lattice is an example of the \textbf{partial line graph} construction introduced by Miyahara \textit{et al.} \cite{Miyahara_2005,Kubo_2006}, and squaring ${\sf T}$ extends the construction to a broader family of decorated lattices.

\subsection{Compact localized states}

To conclude this section, we examine the relation between resonance-type flat bands and localized states, using the lattice of Fig.~6(a) as an example. Replacing $(\phi_1,\phi_2)$ by $(k_{\rm x},k_{\rm y})$ in Eq.~\eqref{eq:idle1}, the creation operator for the $+t$ flat band is
\begin{equation}
a^\dagger ({\bm k}) = (1+e^{i k_{\rm y}})\{ c^\dagger_2 ({\bm k})+c^\dagger_3 ({\bm k}) \}
- (1+e^{i k_{\rm x}})\{ c^\dagger_4({\bm k}) + c^\dagger_5 ({\bm k}) \} .
\end{equation}
Because $a^\dagger({\bm k})$ vanishes at ${\bm K}=(\pi,\pi)$, where the flat band touches a dispersive band, normalizing it introduces an unavoidable singularity that prevents the construction of an exponentially localized Wannier function for this band alone.\footnote{The coefficient vector has norm $Z({\bm k})=2\sqrt{2+\cos k_{\rm x}+\cos k_{\rm y}}$, which vanishes at ${\bm K}=(\pi,\pi)$. Approaching ${\bm K}$ along the $k_{\rm x}$ direction selects the vertical orbital ($c^\dagger_4+c^\dagger_5$), whereas approaching along the $k_{\rm y}$ direction selects the horizontal orbital ($c^\dagger_2+c^\dagger_3$), so even the projector onto the normalized Bloch state has no unique limit at ${\bm K}$.}

A much more transparent real-space representation is obtained by taking the inverse Fourier transform of the \emph{unnormalized} operator $a^\dagger({\bm k})$. Letting ${\bm R}$ denote the position of a unit cell and ${\bm e}_{\rm x}, {\bm e}_{\rm y}$ the unit vectors along the ${\rm x}$ and ${\rm y}$ directions, we obtain
\begin{align}
a^\dagger ({\bm R}) &= c^\dagger_2 ({\bm R})+c^\dagger_3 ({\bm R})
+c^\dagger_2 ({\bm R}+{\bm e}_{\rm y})+c^\dagger_3 ({\bm R}+{\bm e}_{\rm y}) \nonumber \\
&\quad-\{ c^\dagger_4 ({\bm R})+c^\dagger_5 ({\bm R})
+c^\dagger_4 ({\bm R}+{\bm e}_{\rm x})+c^\dagger_5 ({\bm R}+{\bm e}_{\rm x}) \},
\label{eq:localized}
\end{align}
where $c_a^\dagger({\bm R})$ creates a particle on site $a$ in unit cell ${\bm R}$. As depicted by the shaded square in Fig.~6(a), the molecular orbitals on the four edges are connected in resonance---with amplitude $+1$ on the horizontal dimers and $-1$ on the vertical dimers---so that the incoming amplitudes cancel at every corner, confining the state strictly within a single square.

Neighboring squares overlap, so these compact localized states form a nonorthogonal set.\footnote{In fact, on a periodic lattice with $N_{\rm c}$ unit cells and even linear dimensions in both directions, the alternating sum of these translates vanishes because $a^\dagger({\bm K})=0$, leaving $N_{\rm c}-1$ linearly independent states. At ${\bm K}=(\pi,\pi)$, where the flat band touches the dispersive band, $c^\dagger_2({\bm K})+c^\dagger_3({\bm K})$ and $c^\dagger_4({\bm K})+c^\dagger_5({\bm K})$ independently create eigenstates (corresponding to $\phi_1=\phi_2=\pi$ in Sec.~4.1), accounting for all $N_{\rm c}+1$ eigenstates at $\varepsilon=+t$.}
Moreover, because this confinement relies on delicate destructive interference at the corners, it is fragile against changes in the hopping amplitudes $t_{i,j}$, unlike the imbalance-type flat bands of the previous section.

As illustrated by this example, a hallmark of resonance-type flat bands is that they admit such compact (though nonorthogonal) localized eigenstates. These states also play an essential role in nonperturbative treatments of interactions, such as rigorous proofs of ferromagnetism in the Hubbard model.

\section{Conclusion}
In this article, we have presented two general mechanisms for constructing tight-binding models with flat bands---the imbalance mechanism and the resonance mechanism---both based on the correspondence between a hopping matrix and its underlying graph. This twofold classification is introduced 
for clarity, and the distinction between them is not always sharp. On the Lieb lattice, for instance, sublattice imbalance explains why the flat band survives random hopping, while in the uniform-hopping case the resonance picture allows us to explicitly construct compact localized states supported on individual plaquettes. More broadly, many flat bands can be viewed as a harmony among molecules embedded in a lattice.

Due to space constraints, we have presented only a few concrete examples, but readers can easily construct many new flat-band models by varying the parent bipartite graph and examining the two graphs obtained by squaring its hopping matrix. Experimentalists may even be inspired to synthesize candidate materials in the laboratory; indeed, a theoretical proposal \cite{Imada_2000} motivated a search for superconductors with flat-band lattice structures, reported in \emph{Kotai Butsuri} \cite{kotai_Akimitsu}.

Finally, we briefly mention several related topics that could not be covered here. The counting argument in Sec.~3 is a finite-dimensional analog of the Atiyah--Singer index theorem. In the language of Witten's supersymmetric quantum mechanics \cite{Witten_1982}, one may view ${\sf T}$ in Eq.~\eqref{eq:Tmat1} as a Hermitian supercharge and ${\sf T}^2$ as the supersymmetric Hamiltonian. If we assign positive grading to the $B$ sublattice (using $-{\sf C}$ as the grading operator), the Witten index is given by
\[
 \dim\ker {\sf D}-\dim\ker {\sf D}^\dagger = |B|-|A|,
\]
where ${\sf D}={\sf T}_{AB}$. 
This index counts the difference between the numbers of zero modes on the two sublattices, so its absolute value gives a lower bound on the total number of zero modes; equality holds if and only if all zero modes reside on a single sublattice.
%
Related ideas also appear in the ADHM construction of instantons \cite{Hamanaka_ADHM}. More recently, supersymmetric lattice many-body models have been studied \cite{Fendley_2005,Huijse} whose ground states exhibit macroscopic degeneracy, which may be regarded as a \quotes{many-body flat band}.\footnote{This macroscopic degeneracy is genuinely many-body in origin and cannot be reduced to a degeneracy at zero energy in a one-particle spectrum.}

The correspondence between flux-threaded rings and flat bands in Sec.~4 also enables the study of dispersions that are flat along particular lines or planes in $k$-space, and it would be interesting to explore the topological origins of such partially flat bands. We also had no space to discuss flat bands induced by boundary effects, such as edge states in zigzag-terminated graphene \cite{Fujita_1996,Ryu_Hatsugai_2002} and surface flat bands in noncentrosymmetric superconductors \cite{Schnyder_2011}, or specialized cases in the Hofstadter model where a delicate interplay of boundary conditions and finite-size effects produces flat bands \cite{Katsura_Maruyama_2010,Scaffidi}. Extending the constructions of Secs.~3 and 4 to Bogoliubov--de Gennes Hamiltonians can likewise yield flat bands of Majorana fermions \cite{Biswas_Majorana}.

We have focused here on one-particle states and have not touched upon nonperturbative treatments of interactions in flat-band systems. For readers wishing to explore many-body effects, we recommend the textbooks and introductory articles cited in Sec.~1, as well as the reviews in Refs.~\cite{Liu_2014,Derzhko_2015}. We hope this article serves 
as a useful starting point for flat-band and strongly correlated physics.

\section*{Acknowledgments}
We thank Hideo Aoki, Hal Tasaki, and Akinori Tanaka for the many valuable insights gained through our collaborations. We also thank Takaaki Sera for his assistance with the English translation.

\renewcommand{\refname}{References}

\end{document}